\documentclass[3p,times,procedia]{elsarticle}
\usepackage{ecrc}
\usepackage[bookmarks=false]{hyperref}
    \hypersetup{colorlinks,
      linkcolor=blue,
      citecolor=blue,
      urlcolor=blue}
\usepackage{subcaption}

\volume{00}

\firstpage{1}

\journalname{Procedia Computer Science}

\runauth{H. Schmidt et al.}

\jid{procs}

\usepackage{graphicx}
\usepackage[latin1,utf8]{inputenc}
\usepackage[threshold=0]{csquotes}

\usepackage{amsmath,amssymb,amsfonts}

\usepackage{epsfig}
\usepackage{subcaption}
\usepackage{calc} 
\usepackage{amstext} 
\usepackage{amsthm}
\usepackage{pslatex}
\usepackage{multicol} 
\usepackage{url}
\usepackage{booktabs}
\usepackage{multirow}
\usepackage{tabularx}

\usepackage{pgf,tikz,ifthen} 
\usetikzlibrary{calc,arrows.meta,shapes,backgrounds,positioning,automata,petri}

\colorlet{veccol}{green!50!black}
\colorlet{myred}{red!70!black}
\colorlet{mycontourred}{red!55!black!3} % for contour
\colorlet{mycontourred2}{red!55!black!6} % for contour
\colorlet{myblue}{blue!70!black}
\colorlet{mydarkred}{red!40!black}
\colorlet{mydarkblue}{blue!30!black}
\colorlet{RedCol}{red!80!black}
\colorlet{BlueCol}{blue!80!black}
\colorlet{CoordCol}{black!20!red}

\usepackage{changebar}

\definecolor{codegreen}{rgb}{0,0.6,0}
\definecolor{codegray}{rgb}{0.5,0.5,0.5}
\definecolor{codepurple}{rgb}{0.58,0,0.82}
\definecolor{backcolour}{rgb}{0.95,0.95,0.92} 

\newcommand{\CASTeL}{CASTeL}
\newcommand{\CASTeLogic}{Concurrent Alliances Spatio-Temporal Logic}

\newcounter{notecounter}
\begin{document}
\begin{frontmatter}

\dochead{30th International Conference on Knowledge-Based and Intelligent Information \& Engineering Systems (KES 2026)}%

\definecolor{main}{HTML}{5989cf}    % setting main color to be used
\definecolor{sub}{HTML}{cde4ff}     % setting sub color to be used

\title{Space-Time Metrics and Analysis of Concurrent Networks}

\author[a]{Heinz W. Schmidt\corref{cor1}}
\author[b]{Peter Herrmann}
\author[a]{Maria Spichkova}
\author[a]{James Harland}
\author[a]{Ian Peake}

% IanP ORCID ID: 0000-0003-2136-5714

\address[a]{RMIT University, Melbourne, Australia}
 \address[b]{Norwegian University of Science and Technology (NTNU), Trondheim, Norway}

\begin{abstract} 
Traffic systems combine continuous geometric motion with discrete interaction events, where human-machine cooperation is needed. 
In this paper, we provide an overview of the graph-theoretical and metric models supporting the \emph{Concurrent Alliances Spatio-Temporal Logic} (\CASTeL) approach to reasoning and model-checking of abstract digital twins of such systems.  
We also discuss various models for functional analysis and measurements of continuous variables and discrete processes.

\end{abstract}
%}
%

\cortext[cor1]{Corresponding author: Heinz W. Schmidt. 
ORCID: 0000-0001-6278-4793}
\end{frontmatter}
\email{Heinrich.Schmidt@rmit.edu.au}

%===============================================
\section{Introduction}
\label{sec:introduction}
In our prior work~\cite{schmidt2024spatio}, we proposed 
a model-driven approach called {\em \CASTeL} (short for {\em \CASTeLogic}) for traffic-related modelling, including autonomous control and communication protocols \cite{PuHe:21,PuHT:TVT25}. \CASTeL\ was elaborated to allow for modelling decisions, tactics, and strategies in {\em competitive and cooperative systems}, including  {\em spatial} reasoning about the {\em enforceability of properties}.
We also demonstrated how a model-checking approach can be used to verify \CASTeL-formulae using Coloured or Algebraic Petri Nets (PN for short) as models, including their generalised stochastic versions, which assign marking-specific firing rates to timed transitions. 

In this paper, we provide an overview of the graph-theoretic and metric underpinnings of our models and discuss the functional analysis and measurements of continuous variables and discrete processes.
Traffic systems combine continuous geometric motion with discrete interaction events, making them a natural target for hybrid algebraic–geometric specification to support human-machine cooperation. Our approach represents road networks as metric graphs \cite{KuchmentPeter2008Qgai}, in which edges carry metric structure, allowing vehicle positions, travel distances, and projected trajectories to be expressed over one-dimensional geometric domains.
A vertex abstracts a junction into a single point, with state-dependent stochastic delays derived from more detailed two-dimensional junction maps and control models, along with discrete traffic-light phases.  
Metric graphs provide a mathematical bridge between combinatorial graph structure and continuous analysis: each edge is identified with an interval, so differential, algebraic, and logical constraints may be formulated locally and then composed across the network \cite{BerkolaikoGregory2016Aeit}. In traffic modelling, this supports the systematic “straightening” of curved routes into edge-based space–time representations and, at intersections, the abstraction of crossing volumes into phase-indexed layers of admissible movement or their stochastic summaries.

Based on this geometric interpretation, our models are grounded in a combination of stochasticity, algebraic specification, and PN modelling in the formal specification language Maude \cite{AllMaudeTute2007,QMaude2023} that provides executable rewrite rules. Vehicle motion is specified by conditional space–time equations, logic constraints, and trajectory functions implemented as Maude operations, with the underlying geometric and graph theoretic structures realised in external software. In contrast, discrete PN transitions (in Maude expressed as concurrent rewrite rules) capture events such as overtaking, follower deceleration caused by slower leaders, platoon coordination, cooperative merging, and competitive right-of-way behaviour. Guards on PN transitions are defined from the combined algebraic and geometric specification. Overall, this yields an executable model in which global geometric feasibility and local symbolic event evolution are treated on equal footing.

Our models have two key purposes:

%\noindent
{\bf(1)  MT \em (``modulo theories'')} checking, simulation, and structural induction verification, which means that domain-specific theories are realised externally. Their functions are called from within PN simulators, model-checkers, and provers using their call-in and callback APIs. Thus, we combine executable rewrite models with temporal and probabilistic reasoning using \CASTeL\ fragments related to LTL, PCTL, and TLA-style specifications appropriate to safety, liveness, coordination, and probabilistic performance claims.

%\noindent
{\bf (2) CC \em (``computational coordination'')} uses high-level driver, glue, and plugin code where simulators and model-checkers (with command-line interfaces) are also simple plugins. 
Overall, this combination promises high levels of parallel modelling and simulation: Maude is natively optimised for massively concurrent rewriting in industrial model-checking on multi-threaded multi-CPU servers~\cite{DoCanhMinh2025PMfC}. 
CC achieves coarse-grain parallelism on virtual-machine farms or high-performance clusters in the cloud through parallel and distributed parameter sweeps~\cite{yusuf2017chiminey,spichkova2015scalable,spichkova2016managing}. 
Matrix/vector-based linear algebra and geometry packages are capable of utilising fine-grain GPU parallelism, now available at scale in most data centres for other reasons (e.g., AI training and inference support).

The {\bf contribution} of this paper is the {\em elicitation} of the general hybrid, i.e., stochastic, continuous, or discrete space-time modelling exemplified in our approach. It sits in between discrete macro-models (with a space-time grid of some resolution) often used in automata-based and PN-based model-checking, on the one hand; and continuous space-time micro-models following each particle (object) trajectory, on the other. Due to non-scalability, both macro- and micro-modelling suffer quickly from exponentially growing state spaces and the resulting performance limits. 
A third {\em aspirational} key purpose of our work is the utilisation of compositionality in theory and executing models, contributing to
a {\em novel} notion of {\em abstract digital twin} founded on applied mathematics and theoretical computer science methods.

The paper begins by explaining metric graphs and their techniques. Thereafter, we look at subproblems in the geometrical, temporal, and stochastic domains. We close with a section on related works and a discussion. 

% %========================================
\section{{Metrics}}
\label{sec:metrics}
This section describes how \CASTeL\ is used to evaluate road networks.
After introducing the supporting graph structure for road networks, we define {\em metric graphs}
informally, then present proximity bounding boxes as a core model for cars approaching each other. We conclude with safety heuristic rules and abstract digital twins.

\subsection{Graphs of Road Networks}
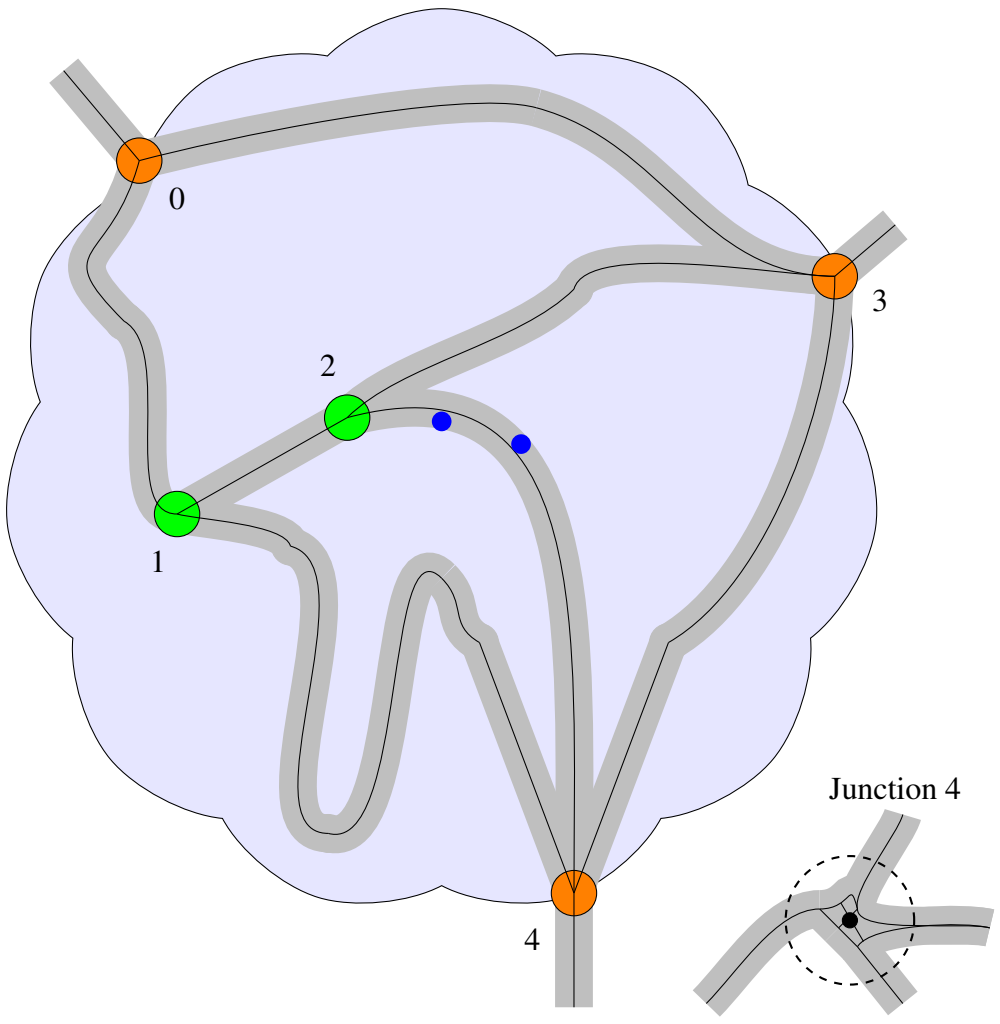
\begin{figure}[tb]
    \centering
\begin{subfigure}{0.42\textwidth}
    \centering
\scalebox{.5}{
\begin{tikzpicture}
  % define tikz shape styles
  \tikzstyle{none}=[inner sep=0mm]
  \tikzstyle{dot}=[inner sep=0.5mm,fill=black,draw=black]
  \tikzstyle{box}=[rectangle,fill=white,draw=black,minimum height=6mm,minimum width=6mm]
  \tikzstyle{green circle}=[circle,fill=green,draw=black,minimum height=6mm,minimum width=6mm]
  \tikzstyle{orange circle}=[circle,fill=orange,draw=black,minimum height=6mm,minimum width=6mm]
  \tikzstyle{junction}=[black,thick,dashed]
  \tikzstyle{road strip}=[color=lightgray, line width=5mm]
  %\tikzstyle{road strip}=[color=red, line width=1cm]
  \tikzstyle{road gap}=[circle, fill=lightgray, draw=lightgray, minimum height=5mm, minimum width=5mm]

   % Dead Spot boundary cloud as background

 \node[cloud, draw, fill=blue!10, minimum width = 11.6cm, minimum height = 12cm, %aspect=2,
	    cloud puffs = 11,cloud puff arc = 90] (cl) at (-3,7.41) {};
% \node[align=center,anchor=center] (cloudlabel) at (cl.center) {Trusted cloud\\services};
 
% \node[cloud, draw, fill=gray!10, minimum width = 8cm, minimum height = 3.8cm, aspect=1.5, cloud puffs = 15, cloud puff arc = 80] (cl) at (0,0) {T};

   % Create all nodes
   % Road network
		\node [style=none] (0) at (-7, 11.4) {};          % node 0
		\node [style=none] (1) at (2.2, 9.87) {};       % node 3
		\node [style=none] (2) at (-1.25, 1.71) {};     % node 4
		\node [style=none] (3) at (-6.5, 6.725) {};     % node 1
		\node [style=none] (4) at (-4.25, 8) {};       % node 2
		\node [style=none] (5) at (-7.2, 9.275) {};
		\node [style=none] (11) at (-5, 6.3) {};
		\node [style=none] (12) at (-3, 5.875) {};
		\node [style=none] (13) at (-4.5, 2.5) {};
		\node [style=none] (14) at (-2.5, 5.025) {};
		\node [style=none] (15) at (-1.75, 12.1) {};
		\node [style=none] (16) at (-1.25, 9.7) {};
		\node [style=none] (17) at (0, 5.025) {};
		\node [style=none] (18) at (3, 10.55) {};        % out line at 3
		\node [style=none] (19) at (-1.25, 0.2) {};      % out line at 4
		\node [style=none] (20) at (-8, 12.59) {};       % out line at 0

    % Junction Sketch
		\node [style=none] (21) at (2, 1.5) {};
		\node [style=none] (22) at (2.5, 1.5) {};
		\node [style=none] (23) at (2.5, 1) {};
		\node [style=none] (24) at (2.25, 1.25) {};
		\node [style=none] (25) at (2.5, 1.5) {};
		\node [style=none] (26) at (0.5, 0.25) {};
		\node [style=none] (27) at (3.1, 2.75) {};
		\node [style=none] (28) at (4.25, 1.25) {};
		\node [style=none] (29) at (4.25, 1.25) {};
		\node [style=none] (30) at (3.1, 0.25) {};
        \node [style=none] (31) at (2.28, 1.58) {};    % cut point NW
        \node [style=none] (32) at (2.58, 1.07) {};    % cut point SE

    % Road strips 
		\draw [style=road strip] (3.center) to (4.center);
		\draw [style=road strip, in=135, out=-105, looseness=1.75] (0.center) to (5.center);
		\draw [style=road strip, in=-180, out=-30, looseness=0.75] (5.center) to (3.center);
                \node [style=road gap] (500) at (5) {};                 % close the gap
		\draw [style=road strip, in=90, out=15, looseness=1.25] (4.center) to (2.center);
		\draw [style=road strip, in=105, out=-15, looseness=0.50] (3.center) to (11.center);
                \node [style=road gap] (500) at (11) {};                % close the gap
        \draw [style=road strip, in=180, out=-15, looseness=0.75] (11.center) to (13.center);
		\draw [style=road strip, in=135, out=-15, looseness=0.75] (13.center) to (12.center);
                \node [style=road gap] (500) at (13) {};                % close the gap
		\draw [style=road strip, in=150, out=-45, looseness=1.25] (12.center) to (14.center);
                \node [style=road gap] (500) at (14) {};                % close the gap
		\draw [style=road strip] (14.center) to (2.center);
		\draw [style=road strip, in=165, out=15, looseness=0.50] (0.center) to (15.center);
		\draw [style=road strip, in=180, out=-15] (15.center) to (1.center);
		\draw [style=road strip, in=-135, out=45, looseness=0.75] (4.center) to (16.center);
                \node [style=road gap] (500) at (16) {};                % close the gap
		\draw [style=road strip, in=180, out=75, looseness=0.50] (16.center) to (1.center);
		\draw [style=road strip, in=30, out=-90, looseness=0.75] (1.center) to (17.center);
		\draw [style=road strip] (17.center) to (2.center);
                \node [style=road gap] (500) at (17) {};                % close the gap        
		\draw [style=road strip] (1.center) to (18.center);
		\draw [style=road strip] (2.center) to (19.center);            % 4 to horizon
		\draw [style=road strip] (0.center) to (20.center);            % 0 to horizon

    % Draw node visuals before mid lines
        \node [orange circle] (100) at (0) {};
		\node [orange circle] (101) at (1) {};
		\node [orange circle] (102) at (2) {};
		\node [green circle]  (103) at (3) {};
		\node [green circle]  (104) at (4) {};
        
    % Mid lines
        \draw (3.center) to (4.center);
		\draw [in=135, out=-105, looseness=1.75] (0.center) to (5.center);
		\draw [in=-180, out=-30, looseness=0.75] (5.center) to (3.center);
		\draw [in=90, out=15, looseness=1.25] (4.center) to (2.center);
		\draw [in=105, out=-15, looseness=0.50] (3.center) to (11.center);
		\draw [in=180, out=-15, looseness=0.75] (11.center) to (13.center);
		\draw [in=135, out=-15, looseness=0.75] (13.center) to (12.center);
		\draw [in=150, out=-45, looseness=1.25] (12.center) to (14.center);
		\draw (14.center) to (2.center);
		\draw [in=165, out=15, looseness=0.50] (0.center) to (15.center);
		\draw [in=180, out=-15] (15.center) to (1.center);
		\draw [in=-135, out=45, looseness=0.75] (4.center) to (16.center);
		\draw [in=180, out=75, looseness=0.50] (16.center) to (1.center);
		\draw [in=30, out=-90, looseness=0.75] (1.center) to (17.center);
		\draw (17.center) to (2.center);
		\draw (1.center) to (18.center);
		\draw (2.center) to (19.center);
		\draw (0.center) to (20.center);
	
        %Labels at very end
        \node [style=none] (6) at (-6.5, 10.9) {\large 0};     % label 0
		\node [style=none] (7) at (2.8, 9.55) {\large 3};      % label 3
		\node [style=none] (8) at (-1.8, 1.1) {\large 4};    % label 4
		\node [style=none] (9) at (-4.5, 8.7) {\large 2};    % label 2
		\node [style=none] (10) at (-6.75, 6.1) {\large 1};  % label 1
        \node [style=none] (10) at (3,3.1) {\large Junction  4};  % label 1

        % Car tokens
        
        \fill[blue] (-3, 7.95) circle (1.3mm);
        \fill[blue] (-1.95, 7.65) circle (1.3mm);

        % Junction contraction

        % road strips and bends
        \draw [style=road strip] (21.center) to (24.center);
		\draw [style=road strip] (25.center) to (24.center);
		\draw [style=road strip] (24.center) to (23.center);
		\draw [style=road strip, in=360, out=105, looseness=2.25] (22.center) to (21.center);
                \node [style=road gap] (500) at (22) {};                % close the gap
		\draw [style=road strip, in=45, out=-180, looseness=0.75] (21.center) to (26.center);
		\draw [style=road strip, in=105, out=-105, looseness=0.50] (27.center) to (25.center);
		\draw [style=road strip, in=165, out=-90, looseness=0.50] (25.center) to (28.center);
		\draw [style=road strip, in=60, out=165, looseness=0.50] (29.center) to (23.center);
		\draw [style=road strip] (23.center) to (30.center);

        % Midlines
        \draw (21.center) to (24.center);
		\draw (25.center) to (24.center);
		\draw (24.center) to (23.center);
		\draw [in=360, out=105, looseness=2.25] (22.center) to (21.center);
		\draw [in=45, out=-180, looseness=0.75] (21.center) to (26.center);
		\draw [in=105, out=-105, looseness=0.50] (27.center) to (25.center);
		\draw [in=165, out=-90, looseness=0.50] (25.center) to (28.center);
		\draw [in=60, out=165, looseness=0.50] (29.center) to (23.center);
		\draw (23.center) to (30.center);
        \draw (31.center) to (32.center);
	
        % Offset Junction zoom: Central highlight
        % on top hence last
        \draw [junction] (2.4, 1.35) circle (0.85cm);
        \draw [dot]      (2.4, 1.35) circle (1mm);

\end{tikzpicture} 
}
\subcaption{Road network with details of junction 4}
\label{fig:RoadLayoutSimple}
\end{subfigure}
\begin{subfigure}{0.57\textwidth}
    \centering
\scalebox{.67}{
\begin{tikzpicture}[>=Latex,line join=bevel,scale=0.51]
  \pgfsetlinewidth{1bp}
  \tikzset{>=latex} % for LaTeX arrow head
  \tikzstyle{axis}=[->, line cap=round, color=black]
  \tikzstyle{meshline}=[ line width=0mm, color=gray]
  \tikzstyle{tline}=[--,thin, color=CoordCol]

  % AXES
  \fill[black] (12,0) circle(3pt) ; %node[right=20,below=20]{$3D Coord Sys$};
  \draw[axis] (12.0,0) -- (12.0,21.1) node[above right]{$y$ (Distance)};
  \draw[axis] (11.7,0) -- (22.5,0) node[below left]{$x$ (Time)};
%  \draw[axis] (0,0) -- (11,0) node[below left]{$x$};

% Linearized mesh
  % Verticals
\draw[meshline] (14,0) -- (14,21.1);
\draw[meshline] (16,0) -- (16,21.1);
\draw[meshline] (18,0) -- (18,21.1);
\draw[meshline] (20,0) -- (20,21.1);
\draw[meshline] (22,0) -- (22,21.1);
  % Horizontals
\draw[meshline] (12,20.6) node [left]{$p_0$} -- (22,20.6);
\draw[meshline] (12,15.65) node [left]{$p_1$} -- (22,15.65);
\draw[meshline] (12,10.8) node [left]{$p_2$} -- (22,10.8);
\draw[meshline] (12,0.7) node [left]{$p_4$} -- (22,0.7);
% Car trajectories
\draw[color=blue] (12,20.6) -- (14.3,15.65) -- (15.3,10.8) -- (16.3,10.8) -- (19.6667,0.7);
\draw[color=blue] (13.3889,0.7) -- (19,10.8) -- (19.5,10.8) -- (20.3,15.65) -- (22,20.6);

% PBB Time interval with labels t1, t2
\draw[line width=0mm, color=CoordCol] (16.5,0) -- (16.5,21.1);
\draw[line width=0mm, color=CoordCol] (16.5,0) node [below] {$t_1$};

\draw[line width=0mm, color=CoordCol] (18.1,0) -- (18.1,21.1);
\draw[line width=0mm, color=CoordCol] (18.1,0) node [below] {$t_2$};

% PBB Space interval with labels d1, d2
\draw[line width=0mm, color=CoordCol] (12,10.2) -- (22,10.2);
\draw[line width=0mm, color=CoordCol] (12,9.8) node [left] {$d_1$};
\draw[line width=0mm, color=CoordCol] (12,5.35) -- (22,5.35);
\draw[line width=0mm, color=CoordCol] (12,5.35) node [left] {$d_2$};

% Proximity bounding box -- Parallelogram
\draw[color=CoordCol, ultra thick] (18.1,9.2)  -- (16.5,10.2) --
 (16.5,6.3) -- (18.1,5.35) -- (18.1,9.2);
 
  \pgfsetcolor{black}

  % BEGIN GRAPH

  % Edge: 0 -> 1
  \draw [] (141.01bp,569.63bp) .. controls (127.8bp,556.41bp) and (110.89bp,539.17bp)  .. (110.89bp,463.5bp);
 
  % Curved Space-Time Mesh 0 -> 1 
  % shift steps (-20, -19)
  \draw [color=gray, line width=0mm] (121.01bp,550.63bp) .. controls (107.8bp,537.41bp) and (90.89bp,520.17bp)  .. (90.89bp,444.5bp);
  \draw [color=gray, line width=0mm] (101.01bp,531.63bp) .. controls  (87.8bp,518.41bp) and (70.89bp,501.17bp)  .. (70.89bp,425.5bp);
  \draw [color=gray, line width=0mm]  (81.01bp,511.63bp) .. controls  (67.8bp,498.41bp) and (50.89bp,481.17bp)  .. (50.89bp,405.5bp);

  \draw[meshline] (4.95,20.13,0) -- (4.95,20.13,8);
  \draw[meshline] (4.10,18.38,0) -- (4.10,18.38,8);
  \draw[meshline] (3.98,17.38,0) -- (3.98,17.38,8);
  \draw[meshline] (3.80,16.30,0) -- (3.80,16.30,8);

  \definecolor{strokecol}{rgb}{0.0,0.0,0.0}
  \pgfsetstrokecolor{strokecol}
  \draw (146bp,534.2bp) node {$d=7$};
  \draw (162bp,517.7bp) node {$l=(2,1)$};
  \draw (148bp,501.2bp) node {$m=50$};
  \draw (145bp,484.7bp) node {$w=8$};
  % Edge: 0 -> 3
  \draw [] (173.06bp,583.5bp) .. controls (243.46bp,583.5bp) and (259.46bp,154.5bp)  .. (189.06bp,154.5bp);
  \draw (251bp,519.2bp) node {$d=20$};
  \draw (264bp,499.7bp) node {$l=(1,1)$};
  \draw (256bp,483.2bp) node {$m=50$};
  \draw (258bp,466.7bp) node {$w=16$};
  % Edge: 1 -> 2
  \draw [] (110.89bp,427.28bp) .. controls (110.89bp,401.12bp) and (110.89bp,351.66bp)  .. (110.89bp,325.58bp);
  \draw (139bp,396.2bp) node {$d=4$};
  \draw (155bp,379.7bp) node {$l=(2,2)$};
  \draw (140bp,363.2bp) node {$m=60$};
  \draw (138bp,346.7bp) node {$w=5$};
  % Edge: 1 -> 4
  \draw [] (102.93bp,428.81bp) .. controls (64.69bp,351.87bp) and (-31.531bp,18.0bp)  .. (76.718bp,18.0bp);
  \draw (10bp,278.2bp) node {$d=22$};
  \draw (2bp,261.7bp) node {$l=(1,2)$};
  \draw (7bp,245.2bp) node {$m=40$};
  \draw (8bp,227bp) node {$w=30$};
  % Edge: 2 -> 3
  \draw [] (112.6bp,289.39bp) .. controls (115.15bp,268.75bp) and (121.05bp,233.34bp)  .. (133.64bp,205.5bp) .. controls (139.82bp,191.82bp) and (150.08bp,178.15bp)  .. (158.11bp,168.57bp);
  \draw (163bp,258.2bp) node {$d=18$};
  \draw (176bp,241.7bp) node {$l=(2,2)$};
  \draw (161bp,225.2bp) node {$m=50$};
  \draw (162bp,208.7bp) node {$w=12$};
  % Edge: 2 -> 4
  \draw [] (109.97bp,289.16bp) .. controls (108.75bp,265.99bp) and (106.53bp,223.66bp)  .. (104.64bp,187.5bp) .. controls (101.75bp,132.21bp) and (98.356bp,66.718bp)  .. (96.778bp,36.223bp);
  \draw (70bp,134.2bp) node {$d=17$};
  \draw (66bp,117.7bp) node {$l=(2,2)$};
  \draw (69bp,101.2bp) node {$m=70$};
  \draw (70bp,84.7bp) node {$w=10$};
  % Edge: 3 -> 4
  \draw [] (161.4bp,138.07bp) .. controls (147.12bp,112.13bp) and (118.48bp,60.072bp)  .. (104.28bp,34.249bp);
  \draw (163bp,90.2bp) node {$d=18$};
  \draw (176bp,73.7bp) node {$l=(2,2)$};
  \draw (161bp,57.2bp) node {$m=60$};
  \draw (162bp,40.2bp) node {$w=10$};
  % Node: 0
\begin{scope}
  \definecolor{strokecol}{rgb}{0.0,0.0,0.0}
  \pgfsetstrokecolor{strokecol}
  \definecolor{fillcol}{rgb}{1.0,0.65,0.0}
  \pgfsetfillcolor{fillcol}
  \filldraw [opacity=1] (153.89bp,583.5bp) ellipse (18.0bp and 18.0bp);
  \draw (153.89bp,583.5bp) node {0};
  \draw (195.0bp,610.0bp) node {$[4\mapsto 1]$};
\end{scope}
  % Node: 1
\begin{scope}
  \definecolor{strokecol}{rgb}{0.0,0.0,0.0}
  \pgfsetstrokecolor{strokecol}
  \definecolor{fillcol}{rgb}{0.0,1.0,0.0}
  \pgfsetfillcolor{fillcol}
  \filldraw [opacity=1] (110.89bp,445.5bp) ellipse (18.0bp and 18.0bp);
  \draw (110.89bp,445.5bp) node {1};
  \draw (160.0bp,445.5bp) node {$[3\mapsto 2,$};
  \draw (162.0bp,428.5bp) node {$4\mapsto 2]$};
\end{scope}
  % Node: 3
\begin{scope}
  \definecolor{strokecol}{rgb}{0.0,0.0,0.0}
  \pgfsetstrokecolor{strokecol}
  \definecolor{fillcol}{rgb}{1.0,0.65,0.0}
  \pgfsetfillcolor{fillcol}
  \filldraw [opacity=1] (169.89bp,154.5bp) ellipse (18.0bp and 18.0bp);
  \draw (169.89bp,154.5bp) node {3};
\end{scope}
  % Node: 2
\begin{scope}
  \definecolor{strokecol}{rgb}{0.0,0.0,0.0}
  \pgfsetstrokecolor{strokecol}
  \definecolor{fillcol}{rgb}{0.0,1.0,0.0}
  \pgfsetfillcolor{fillcol}
  \filldraw [opacity=1] (110.89bp,307.5bp) ellipse (18.0bp and 18.0bp);
  \draw (110.89bp,307.5bp) node {2};
  \draw (160.0bp,307.5bp) node {$[0\mapsto 1]$};
\end{scope}
  % Node: 4
\begin{scope}
  \definecolor{strokecol}{rgb}{0.0,0.0,0.0}
  \pgfsetstrokecolor{strokecol}
  \definecolor{fillcol}{rgb}{1.0,0.65,0.0}
  \pgfsetfillcolor{fillcol}
  \filldraw [opacity=1] (95.89bp,18.0bp) ellipse (18.0bp and 18.0bp);
  \draw (95.887bp,18.0bp) node {4};
  \draw (145.0bp,10.0bp) node {$[0\mapsto 2]$};
\end{scope}
  
% END GRAPH

% Cars -- dots on graph
% Cars on graph edge
\fill[blue] (3.7,6.9) circle(2.5mm);
\fill[blue] (3.79,9.17) circle(2.5mm);

% Cars -- dots in space-time map -- shown at the same time on the graph
\fill[blue] (16.85,6.9) circle(1.5mm);
\fill[blue] (16.85,9.17) circle(1.5mm);

% Car labels
\draw[blue] (16.65,6.9) node [left] {$c_2$};
\draw[blue] (16.65,9.17) node [left] {$c_1$};

\end{tikzpicture}
}
\subcaption{Corresponding graph (left) and details of metric space (right)}
 \label{fig:MetricTopology}
\end{subfigure}
%   \scalebox{.55}
%    {
%    \input{Figures/tikzRoadNetwork3}
%    } \scalebox{.6}
%    {
%    \input{Figures/tikzMetricTopology4}
%    }
    \caption{Simple road network (a) and corresponding metric graph details (b). %Metric Topology of the road network.
    }
\end{figure}

We define a road network (see Fig.~\ref{fig:RoadLayoutSimple}) as a spatially limited area with roads and junctions. The latter are marked orange if they are {\em boundary} junctions and green otherwise, i.e., if they are {\em internal} junctions.

The graph on the left side of Fig.~\ref{fig:MetricTopology} abstracts from the road network in Fig.~\ref{fig:RoadLayoutSimple}. Junctions are represented by vertices and roads by edges. Colours and labels capture relevant attributes.   
This setting allows us to compute the shortest path from any vertex to any other, independent of mobile ``payloads'', e.g., heavy vehicles, cars, pedestrians, and smart devices.
For instance, knowing the lengths of the edges in the graph makes it easy to calculate the shortest path from vertex $2$ to the boundary vertex $0$ via internal vertex $1$.
Moreover, traffic sensor data can be used to determine probabilities for traffic traversing certain edges in the graph. Theoretical statistical research \cite{SchapiraMichael2017ORvR,BarankaiNorbert2012Eons} has shown that stochastic traffic flow models may outperform shortest-path routing in accuracy by allowing the models to change edge weights depending on road congestion. Probabilistic edge choice then allows us to follow composition rules of queuing networks or electric circuit diagrams when the available time window is sufficiently large.
In such routing, over all cars, all possible paths to the destination are taken with a probability or stochastic rate that may adapt to congestion periods.

If a crossing with traffic lights is complex, its details may be abstracted into a subgraph as well; see at the bottom right of Fig.~\ref{fig:RoadLayoutSimple} for the map of junction 4.
For each green phase of the traffic light, the graph uses only edges for the traffic allowed during this phase.
After the time for a phase has passed, the graph will be adjusted to reflect the next one. 
We can assign each car to a single edge for any time point in a simulation or proof. In Fig.~\ref{fig:RoadLayoutSimple}, the two cars marked by blue dots are both assigned to the edge between vertex $2$ and vertex $4$.

Graph vertices are numbered like the junctions in the road network. Attribute $d$ refers to the edge length, i.e., the distance between junctions; $l$ refers to the number of lanes in each direction; $m$ refers to the maximum allowed speed; and $w$ refers to the weighted distance of the road, which depends on road properties and current congestion.
Let us define $Len(e)$ as the length of edge $e$ in the graph. Then a location $Loc_t(c)=(e,p)$ of a car $c$ at time $t$ returns the current edge $e$ and the position $p$ ($0\leq p<Len(e)$) of $c$ on edge $e$.
For instance, assuming $Len(\langle 2, 4 \rangle) = 17$ as shown in the corresponding annotation, the location of the car $c_1$ closer to vertex 2 at the current point in time $t_{now}$ can be modelled as $Loc_{t_{now}}(c_1)=(\langle 2, 4 \rangle,3.6)$.
By $Loc_t(c) = (e,0)$, we describe that the car $c$ is still at the source vertex of edge $e$ but is already ``committed'' to proceed via edge $e$.
This representation obviates the need to consider vertices in detail when stochastic models provide sufficient accuracy in modelling and simulation.

Experience with model-checking cooperative autonomous vehicular protocols, e.g., \cite{PuHT:TVT25}, showed that state space explosion is a severe problem even for moderately sized road networks and a limited number of cars. 

The traffic simulation environment \textit{Simulation of Urban MObility} (SUMO)~\cite{SUMO:18} offers micro-traffic simulation with, amongst others, open street data, mapping transport infrastructure realistically, including crossings and their traffic-light phases.
Like simulators in general, however, it only allows checking a limited number of trajectories, so general statements about system properties are not possible.

\subsection{Metric Graphs and Geometry}
\label{sec:metrics:metric_graphs}
As an extension to the graphs of road networks, we also studied so-called \textit{metric graphs} that allow modellers to use projective geometry theory combined with graph theory by simplifying the actual non-linear 3D-trajectories of objects. 
As illustrated on the right side of Fig.~\ref{fig:MetricTopology}, we abstract vehicles on a roadmap using piece-wise linear polygons on planar space-time sheets over edges.
The 3D-width of the curved space-time volume over an actual road is not only straightened but also projected onto the sheet, disregarding the lanes and their widths. This dramatically reduces the state-space, not only by a factor proportional to the average number of lanes but also by abstracting from the massive numbers of interleavings of real-traffic interferences resulting from cars driving in a line, forcibly overtaking, or pushing into another's lane, and so forth. 
Likewise, if crossing details have to be modelled for some reason by a subgraph per traffic-light phase (akin to SUMO), then in the resulting space-time sheets over the (green-lighted) edges, we abstract from rare interference events such as drivers running red lights but gain dramatically through state space reduction by the separation of phases. 

As an example, we show the behaviours of the two involved vehicles $c_1$ and $c_2$ as two trajectories on the two-dimensional metric graph on the right side of Fig.~\ref{fig:MetricTopology}.
For instance, one can easily see that both vehicles pass position $p_1$ (at vertex $1$) without stopping but come to a halt at $p_2$. 
The overall gain of this abstraction is obvious, but it also enables us to use efficient linear algebra and projective analytic geometry packages for 
model-checking modulo projective analytic geometry, limiting the prover or model-checker to what it is good at: symbolic reasoning and massive discrete state space exploration. 
As depicted in the metric graph in Fig.~\ref{fig:MetricTopology}, one can now also simulate crossings and road segments separately, measure stochastic rates under certain constraints, and try to combine these rates for longer periods of time. If they accurately predict outgoing traffic under incoming priors, the abstract model can be further collapsed, forgetting the spatial details of an edge (road segment) or vertex (crossing).

\begin{figure}
    \centering
    \includegraphics[width=0.73\linewidth]{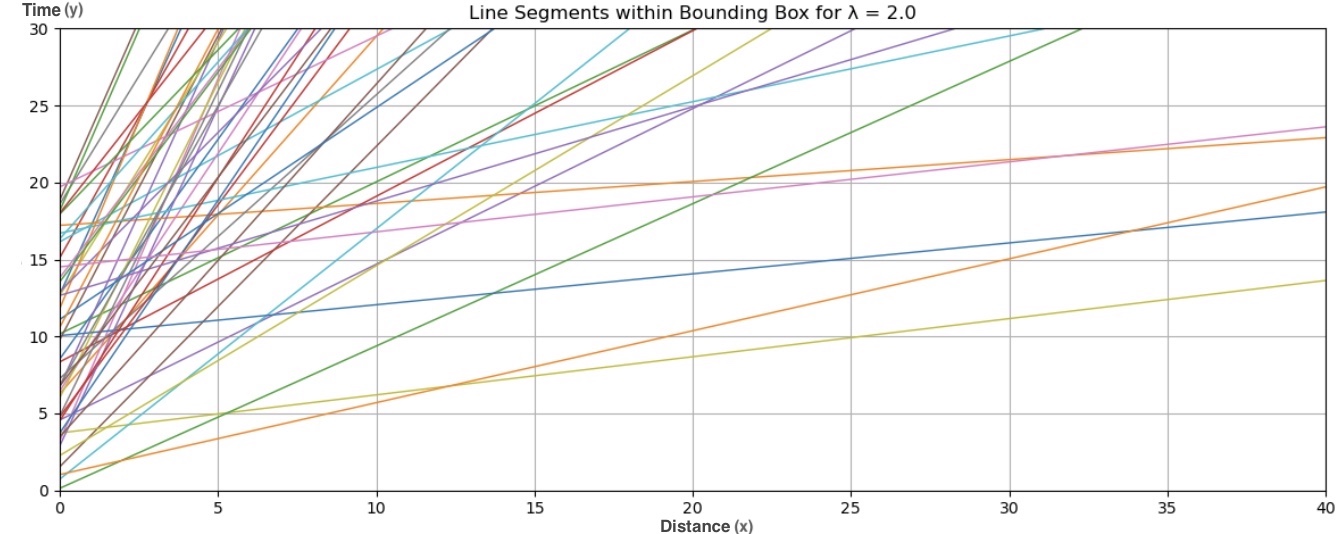}
    \includegraphics[width=0.73\linewidth]{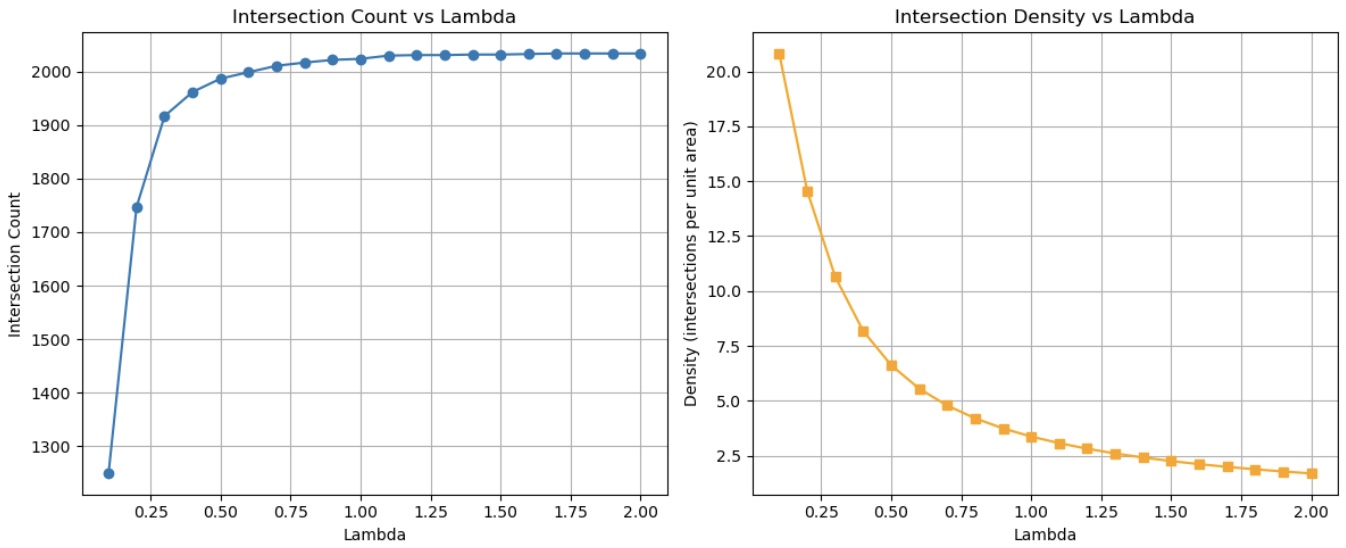}
    \caption{With simple coordinate system transformations (here scaling), counting properties of a set of random lines (top) using space-time windows (bounded by a vertical $\lambda x_c$ with $x_c=20$) is equivalent to measuring an infinite class of different sets of lines with similar distributions, here intersections total (left bottom) vs. pro rata (right bottom). It is worth noting that each line is defined by the entry time and speed of a car at the edge source, i.e., $x=0$. Hence the distribution of the car payload defines all properties computed once and remapped by the affine transformation.}
    \label{fig:spacetimecounts}
\end{figure}

Another important benefit of our metric graph approach is the use of linear algebra for space-only or space-time analysis. Matrix-vector algorithms permit simplifying various algorithms by utilising well-known equivalences.
For example, it is straightforward to see (and verify algebraically) the affine transformation equivalence of stretching the time axis (the temporal ``ruler'') versus shrinking the spatial distance axis of space-time sheets (the spatial ``ruler''). Hence, within tight bounds for otherwise random arrivals and speeds, we can solve a payload of stochastic car trajectories for their intersection only once and with the best-known efficiency under the given constraints. Then, one calculates various measures linearly, some linear in the number of lines and others in the number of solutions. 
Fig. \ref{fig:spacetimecounts} illustrates this for a simple parametrised measurement scenario. The top shows some randomly generated line segments in a bounded space-time window. The bottom depicts two measures as functions of the space-scaling factor $\lambda$  (on the $x$-coordinate). Thus, in the model-checking search for counterexamples, as in the generation of PN simulations, we can sweep over infinite classes of random payloads (car traces), including certain stochastic perturbations, by computing a characteristic space-time sheet and using projective geometric ``magic'' for analysing continuous functions on such maps in the code, which implements projective space-time algorithms--called by a model-checker or PN simulator. 

%\subsection{Characteristic Linear Approximation of Payload}
%Maybe Fig. 3 and related text should be parked here. We can later see, what geometric payload parametrisation needs to be explained in general terms.

\subsection{Proximity Bounding Boxes and Closure}
The proximity of two cars at a certain point in time can be modelled by a \textit{Proximity Bounding Box} (PBB), see also \cite{schmidt2024spatio}.
An example is the red parallelogram in the metric graph of Fig.~\ref{fig:MetricTopology} that indicates that the two cars $c_1$ and $c_2$ operating in opposite directions are close between the points $d_1$ and $d_2$ in the time interval between $t_1$ and $t_2$.
%We assume that there is time cut $z=t$ intersecting with all PBBs. If we order them by space, the first and last car trajectory may not be in proximity at $t$ or any other time. 
%
We can compute the intersection $[t_e,t_l]$ of the durations (time intervals) of all PBBs. It must be non-zero because it contains at least the point in time $[t,t]$. Realistically, we want $t_e<t_l$, and moreover, $t_l-t_e$ sufficiently large to permit message transfer up to a bound defined by the communication technology and the message size; see~\cite{PuHT:TVT25}. However, for a technology-independent approach, we abstract and project. Therefore, we idealise and accept semipositive durations, i.e., $t_l-t_e\geq 0$. $t_e$ is the maximum of all start times of these PBBs, i.e., their bottom lines graphically. Likewise, $t_l$ is the minimum of all end times.
Clearly, this interval $[t_e,t_l]$ intersects with all PBBs considered. Now we restrict each PBB to $[t_e,t_l]$ and take the union of the results to determine the spatial extent (distance covered).

The resulting \textit{Extended PBB} (EPBB) is a uniquely defined proximity measure in that the extent increases towards a bound while its duration shrinks towards $0$. 
If we start with a finite set of arbitrary PBBs, the measure is partial. 
So, during time $[t_e,t_l]$ ($t_e<t_l$), at least with some abstraction, messages can flow over the full extent of the EPBB via the chain of ordered cars in either direction (the spatial order may change during the time interval $[t_e,t_l]$). This formalises the notion of a {\em proximity bubble} in \cite{schmidt2024spatio} geometrically. An EPBB allows messages to spread in both traffic directions, whether for emergency, platoon coordination, or faster message delivery out of a communication dead spot.

\subsection{Safety Heuristic Rules}
\begin{figure}[tb]
\centering
\begin{subfigure}{0.45\linewidth}
   \centering
   \includegraphics[width=0.8\linewidth]{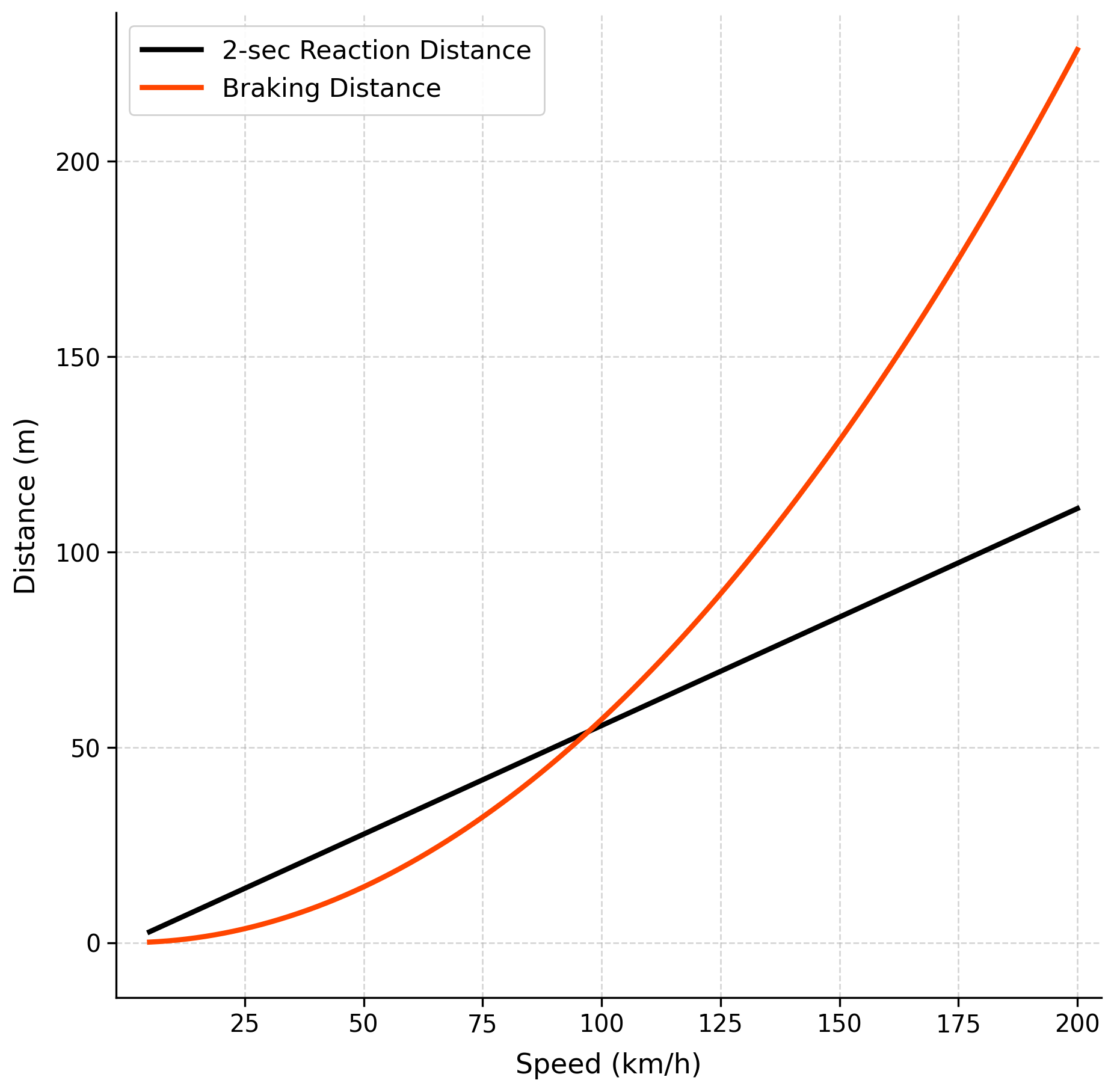}
    %reactionvsbraking.png
    \hfill
    \caption{Braking distance vs. distance travelled while reacting}    \label{fig:reactionvsbreakingdistance}
\end{subfigure}
%\hfill
\begin{subfigure}{0.45\linewidth}
 \centering
\includegraphics[width=\linewidth]{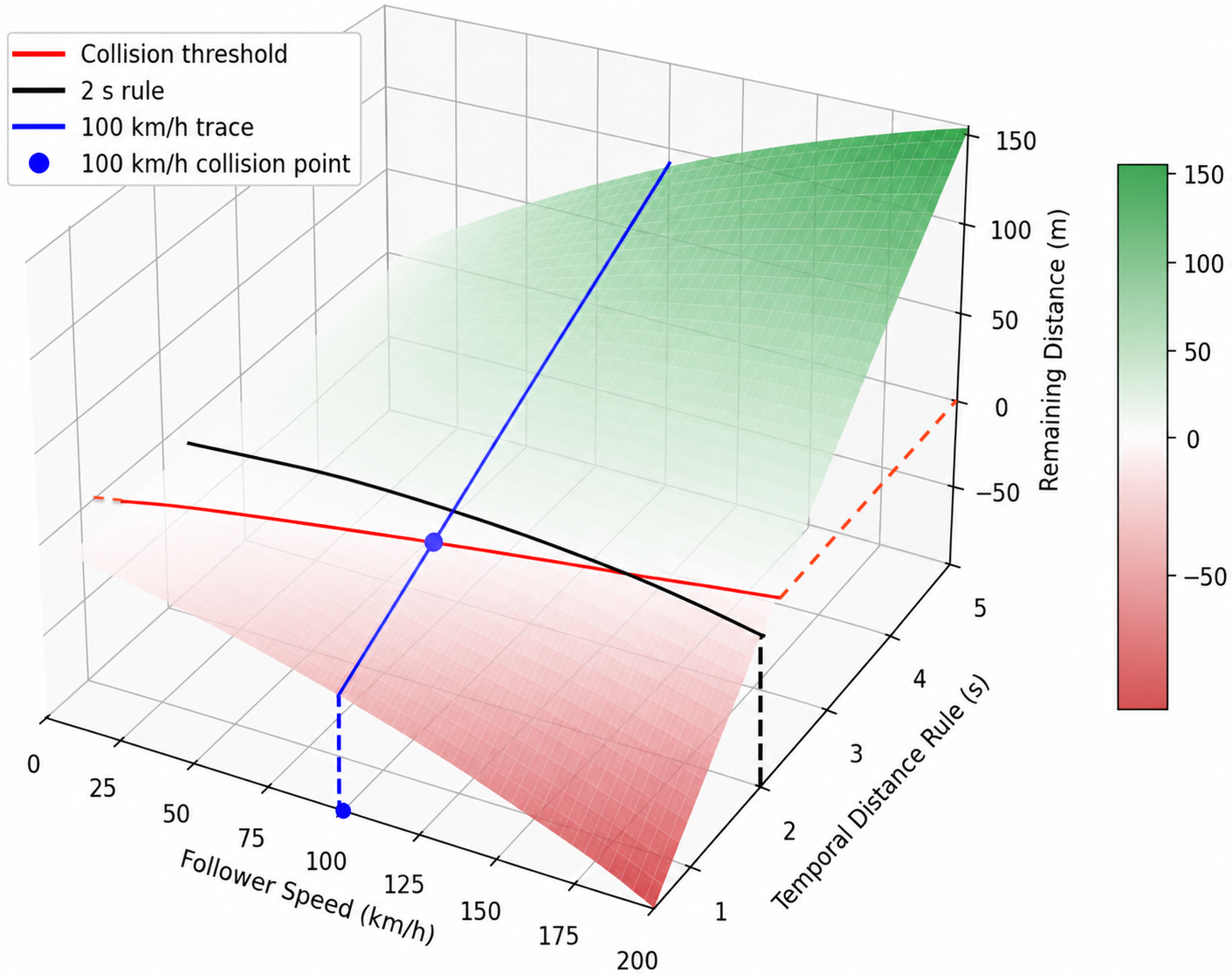}
%Figures/remainingdistance_avg_driver.png
\caption{Remaining distance after complete stop, incl. reaction and braking time}
\label{fig:reactionvsbreakingremainingdistance}
\end{subfigure}
    \caption{Impact of distance, initial speeds and follower's reaction time on preventing rear-end collision accidents. In the scenario shown in (b), the leader is assumed to be $10km/h$ slower to begin with, brakes and comes to a halt. The follower brakes after a reaction time passes (here $1s$).}
    \label{fig:reactionvsbreaking}
\end{figure}

Our approach can be effectively used to analyse the probability of rear-end collisions.
Of course, the likelihood of these accidents depends on the braking distances needed from the current speed to a complete stop, as well as the reaction times of the drivers.
Fig.~\ref{fig:reactionvsbreakingdistance} shows the distances covered within the so-called ``two-second'' rule ($2s$ rule, for short) often recommended by road safety authorities and motor clubs. One picks a fixed stationary object on the roadside, like a tree or traffic signal, and counts two seconds between the lead car (back bumper) and the following car (front bumper) passing the object. The two-second safety gap includes the reaction and braking distances of the following vehicle, while the lead vehicle is still moving to come to a standstill.
Fig. \ref{fig:reactionvsbreakingremainingdistance} shows the remaining distance between two cars following each other after braking and coming to a standstill, including the modelling of a delayed braking start due to the following driver's reaction time.
This distance is plotted as a function of initial speed and initial time separation, which is expressed as a ``safety rule''.

% \begin{figure}
%     \centering
%     \includegraphics[width=0.6\linewidth]{Figures/remainingdistance_avg_driver.png}
%     \caption{Remaining distance between two cars of average mass, as a function of speed and time-distance rule assuming an average driver reaction time of $1s$. }
%     \label{fig:separationrules}
% \end{figure}
As the remaining distance approaches $y=0$, the likelihood of an accident increases.
So, the red line at $y=0$ depicts the collision threshold. The black contour line cuts the remaining-distance surface at $x=2$. I.e., it shows the $2s$ rule.
Of course, the probability of a collision is higher if the initial speed is greater and the initial time separation is shorter. 

Geometrically, the safety contour on this surface shows possible parameters for the minimal safe distance depending on the speed and a discrete classification of the driver (agent), e.g., cautious, average, risk-taking, or reckless. In a model using these parameters, safety may depend on other drivers, as well as road and payload (car) attributes, too.
As an example, the blue contour line shows the remaining distance depending on the temporal distance for a follower speed of 100~km/h.
One can see that the $2s$ rule still works for this speed.

\subsection{Abstract Digital Twin}
Our model contributes to an {\em abstract digital twin} (DT) 
capturing the behavioural and structural relations relevant to analysis while abstracting from low-level geometric road-network or vehicle-specific detail.
An abstract DT sits between a macro-model DT, such as a 3D-design with various data overlays and animations, and a micro-model DT, such as a road network model provided by SUMO.
Stochastically representative simulation runs and counterexamples, i.e., requirement violations, may be replayed on DT maps used by domain experts. This provides insights into the real system and affords what-if scenarios based on verified modelling and simulation.

\section{{Time Scales and Phases}}

Micro-modelling, macro-modelling, and simulation differ with respect to abstraction and state-space reduction, especially regarding hybrid continuous and discrete time modelling.
Changing the values of variables of interest, such as traffic density, may significantly change the phase of traffic-flow behaviour on roads.
Depending on the traffic density, the cars can be {\em bound} such that several cars move as one at the same speed, or they can act fully independently.
In the latter case, they meet only occasionally, and their speeds are often at the maximum allowed speed. 
In this paper, we ignore the occasional and short overtaking or deceleration events and absorb their time into waiting times at crossings.
Likewise, junction traffic-light phases group different kinds of behaviour depending on both the geometry of the selected streams over crossings and the density of the flow.

As discussed in the previous section, continuous time tracking or stochastic rate abstractions add a global time layer to the largely local geometric interactions. As road maps are decomposed and their components are abstracted into metric graphs,
each of their time scales may differ depending on the edge lengths modelled or the level of detail required for junction modelling before abstracting to stochastic rates. 
Since metric graphs are compositional, we compute system properties from component properties via their composition, e.g., traffic phase-dependent delay rates at the vertices.
%For example, vertices may have traffic phase-dependent delay rates; and edges have congestion-dependent edge sheet geometry. 
When these metric graphs are recomposed, their time layers require unification.
Mixing different layers, phases, and time scales into a single model and simulation at the finest time resolution would be wasteful. 
We set boundary constraints, use parameter ranges, and hybrid scale-aware modelling and simulation.

\subsection{Congestion Avoidance and Boundaries}

The impacts of changing traffic behaviour may be combinatorially complex and context-dependent.
For instance, on the one hand, when applied to a dead spot mitigation protocol like those published in~\cite{PuHe:21,PuHT:TVT25} to improve message delivery in cellular dead spots, stationary traffic will significantly delay the eventual delivery of the message after leaving the dead spot.
On the other hand, the same condition increases the PBB for most or all of the payload.
As a consequence, the messages are forwarded to more cars, which can be beneficial after the traffic jam clears up.
Thus, it may significantly speed up the message delivery times.
 Consequently, the pros and cons must be weighed against one another.
Ideally, vehicles stay close together without avoiding speed reductions due to congestion.

\begin{figure}
    \centering
    \hfill
\begin{subfigure}{0.4\linewidth}    
  \centering
  \includegraphics[height=0.92\linewidth, width=\linewidth]  {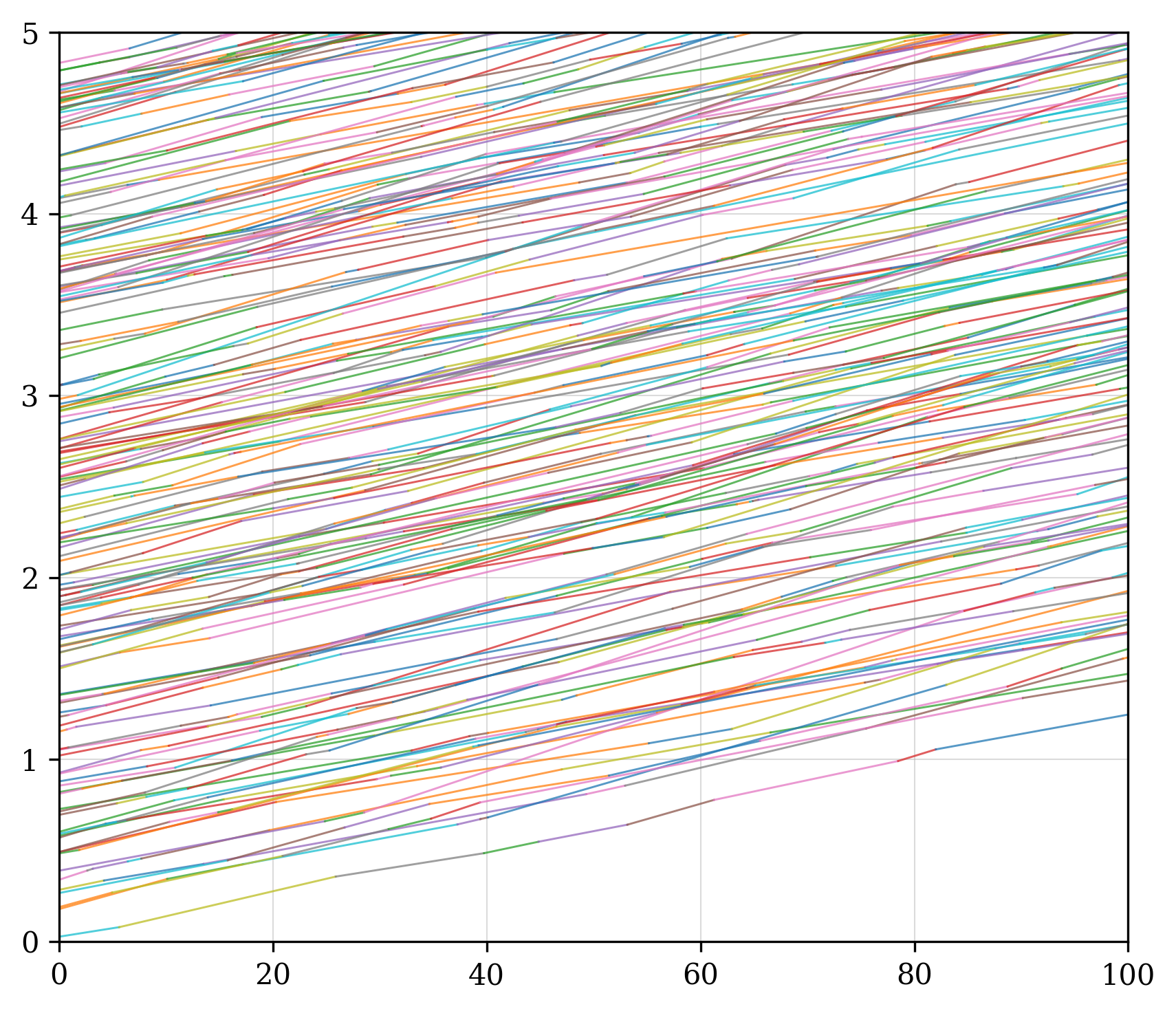}
    \caption{Polygons as car trajectories}
    %\caption{Piecewise linear polygons approximating random car trajectories over $5$ hours and a distance of $100$ $km$.}
    \label{fig:randompolygonspiecewisepolygons}
\end{subfigure}
\hfill
\begin{subfigure}{0.4\linewidth}
\centering
\includegraphics[height=0.913\linewidth, width=1.1\linewidth-20pt]{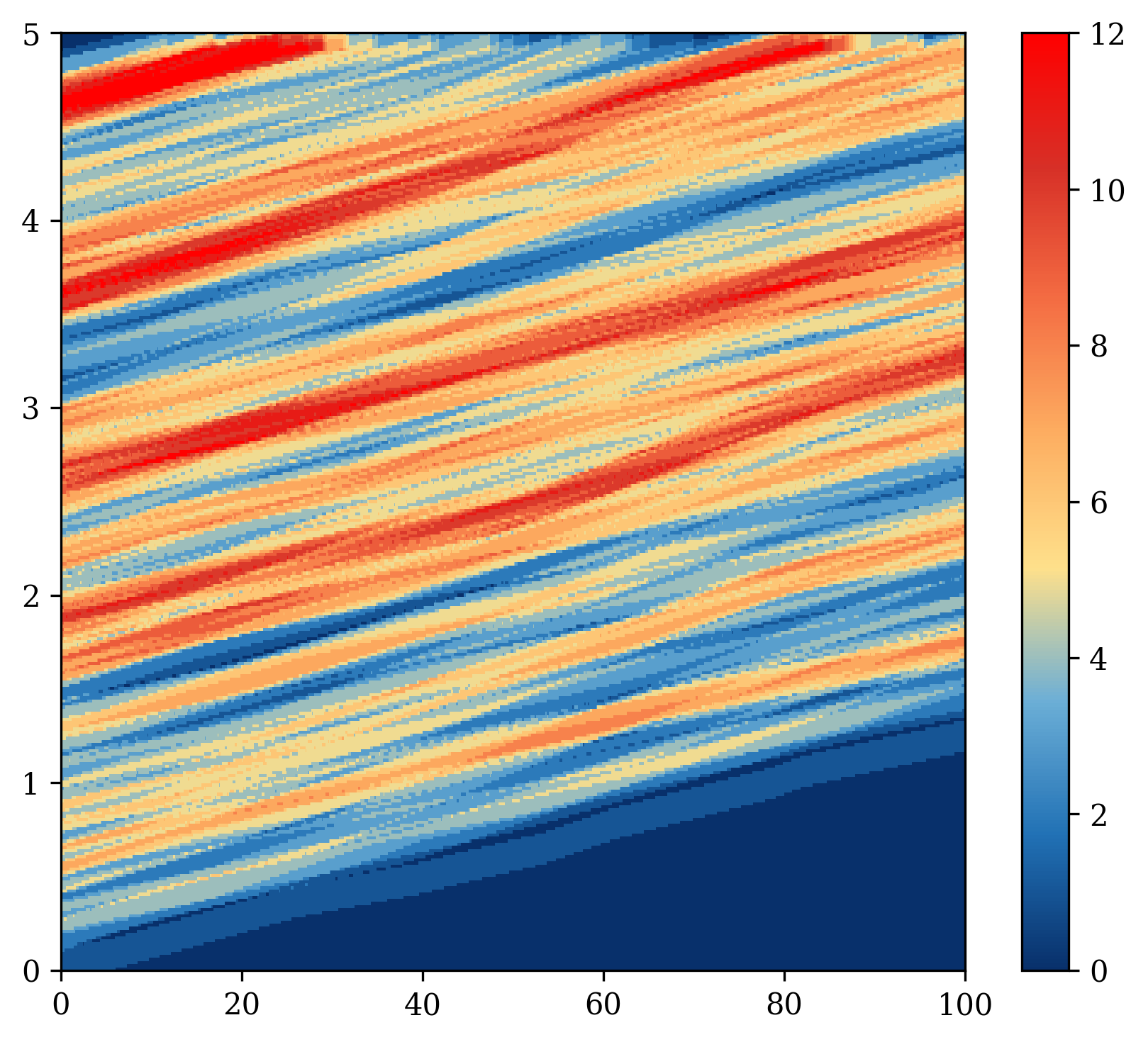}  
\caption{Heatmap of polygon count}
%\caption{Counting polygons to the left as a proxy for density and congestion using a sliding window over the space-time domain.}
\label{fig:randompolygonspoygoncounts}
\end{subfigure}
\hfill
    \caption{Trajectory Density.  Left (a): shows polygon approximations of random trajectories within  parameter constraints over a space-time domain of $100$ km ($x$) and $5$ hours ($y$).
    Right (b): depicts a heat map counting polygons of (a) as a proxy for density and congestion. Polygon counting uses a small sliding window over the space-time domain (here counting a maximum of $12$ polygons).}
    \label{fig:randompolygons}
\end{figure}

This leads us to the question of how these contradictions can be reflected in PN specifications. 
PN transition rules use either Boolean expressions with density or congestion-related parameter variables and functions, or real-valued expressions of such parameterisation for transition rates. If we change the constraints on parameters and parameter ranges between runs, the same PN becomes adaptive to the context; i.e., it adapts to the static context of the road network that spans the geometry and the PN state (marking) space. Moreover, with parameters and functions depending on the payload, the same net adapts to the dynamic context. For example, the parameter ranges of polygon counts in Fig.~\ref{fig:randompolygons} may define such a context.

Our systematic use of metric spaces and geometry for such parameterisation offers entirely novel ways of calculating modulo theory while keeping existing PN methods and tools for simulation and model-checking entirely orthogonal and hence unchanged. Moreover, the mathematically clean orthogonal abstraction and functional approach are perfectly suited for applying massively parallel simulation and model-checking runs. For fine-grained parallelism, matrix parallelism can be exploited with GPUs. For coarse-grain parallelism, graph topology and parameter-space partitioning qualify for distributing parallel workloads to virtual machines and suitable subtasks to processes and threads within these.

To avoid congestion and safety risks, drivers practically make decisions in a narrow context and intuitively derive or integrate variable metrics while being increasingly assisted by GPS input. 
For our explicit geometric and numerical models, however, an overly specific context leads to excessively fine-grained models.
Resolution, simulation cost, and model-checking complexity then grow too rapidly.
Our models, therefore, aim to identify useful sweet spots while also exploring options for scale-free parametrisation.
{\em Our aim is twofold.} 
Firstly, we separate concerns: the independent parameterisation of road-network impact on density from that of the payload, and their mutually dependent impact. This separation enables parallel model sweeps over orthogonal parameters.
In particular, it allows us to factor out payload-oblivious properties and to  compute, simulate, or conduct consistency checks before all payload-characteristic simulations and model checking are commenced. Secondly, complexity is reduced through equivalence and similarity classes, potentially infinite, and by cutting off unrealistic elements, such as irrelevant scenarios or unreachable states. Moreover, we seek heuristics to narrow down specification violations and inconsistencies with high probability. This may be achieved by ordering and reprioritising alternative branches in simulation and modelling.

\subsection{Component-Based Induction on Continuous Time}
\label{sec:componentbasedcontinuous}
Algebraic and PN specifications and models are compositional in a mathematically well-defined sense. 
We have already used this compositionality to separate protocol facets from transport facets in the same model \cite{schmidt2024spatio}. In the approach presented here, component models are associated with junctions (vertices) and roads (edges), i.e., with graph elements. They are then composed according to the graph structure; see Sec.~\ref{sec:metrics:metric_graphs}. The theory of metric graphs guarantees compositionality and provides a mathematical interpretation of hierarchical refinement, including for the space-time sheets, i.e., the associated geometric and temporal (or stochastic) metrics. 

In this approach, a layer of graph attributes is clearly separated from another one of event locations, times, and functions. This separation is about {\em cross-cutting system-level concerns}, not local architectural components. The graph structure forms another layer. Its interpretation defines the overall composition of the models.
The attribute layer includes edge metrics (weight $w(e)$ for each edge $e\in E$). Given two vertices $s \in V$ (source) and $d \in V$ (destination), this layer stores shortest path information from $s$ to $d$ at the source $s$: (a) the target vertex $t \in V$ and thus the next edge $(s,t) \in E$ on the shortest path, and (b) the remaining metric distance $m \in D$ from $s$ to $d$. Technically, this is stored as a map $s\in V \rightarrow [d\in V \rightarrow [t\in V \times m\in D]]$ computed in a single pass over the graph. Attributes in this map are then available in simulation and proof steps locally on vertices and edges when and where cars arrive. 

A further layer, the so-called {\em time layer}, abstracts from continuous time and separates this information out of the automata, PNs, and/or propositional temporal logic state space. 
We advance global continuous time over discrete traffic interaction events on edges, e.g., arrival and departure at junctions, overtaking, and lane changes among adjacent cars. These events include timed junction synchronisation events indicating availability. The exact location and time of an event are calculated modulo geometry and graph topology. We do not have to enforce a single global time for the potentially large metric graph model. Edge computations are parallel. We propagate edge events to a junction vertex if and only if they are ``confirmed'' in time, i.e., the edge has received an event (propagated to it from its source) in the future of the event to propagate to its target. This asynchronous time model allows the time at the edges to drift slightly apart, but it will be resynchronized at critical discrete event time-points.
One can show inductively that this synchronisation of event times in junctions is sufficient to advance time coherently over the entire graph.

The time layer keeps track of the locally confirmed time for each edge, either directly or through the attributes of vehicles on that edge. For each vehicle,  the expected time of at most one calculated event remains unconfirmed: the time at which it exits its current edge.
Consequently, edge time advances in stages as events are confirmed. A speed change or other new event on the single unconfirmed final segment of a vehicle's trajectory polygon toward the edge target is inserted only once it has been confirmed; at that point, the exit event is recalculated as well. 

Harnessed with these layers, state space explosion, conceivably resulting from the Cartesian product of vertex and edge state spaces, can be significantly reduced.
The hierarchical view also supports verification, checking, and simulation of more detailed edge models and  single-junction models, using space-time sheets or stochastic rate tables, respectively. The rate tables are indexed, for example, by low-density periods, rush hours, and similar traffic regimes. 
%This enables the fitting of small models and combinatorial reduction. 
%
We can use variable-length time windows and advance global time across events, which typically occur in leader-follower sequences and need not require comparisons of quadratic complexity for all pairs of cars on the road network. This event-time advance also supports induction proofs and streaming simulations over the sequence of events in a space-time sheet. 
In such methods, time simply advances to the next confirmed event. 

%Also, if a space-time window of a different scale is considered, then
%one can see that there are valleys and peaks, as well as a probability density of the field, i.e. it might be seen as an optimisation task as the autonomous agents or drivers in control do not only have to get from A to B,
%but also have to do so with a minimal measure over the space-time surface, i.e., avoiding traffic jams, accidents, slowdowns, and other interactions.

\subsection{Protocol Variation}
Hybrid %and fluid 
PNs offer a mix of continuous and discrete modelling.
Especially for continuous-time models, these PNs ease the ordering of concurrent events through stochastic rates.
Therefore, they can offer the full advantage of partially-ordered event simulation,
%—using the underlying stochasticity-forgetting PN—
while connecting to Markovian and non-Markovian continuous time models through superimposing the specified transition rates.
Fluid nets are used in petrochemical industrial modelling, where real-valued conditions (pressure, tank levels, etc.) are modelled side-by-side with discrete logic transition rules of system behaviour. Thus, they take continuity partly into a spatially distributed (state or marking) context. 

The mixed continuous-discrete approach taken in this paper (cf. Sec. \ref{sec:componentbasedcontinuous}) extends hybrid modelling fully into continuous space, viz., the abstract geometric space on and around edges. This can be done without an explicit resolution; yet it can be transformed back and forth between discretised geometry scales and PNs at different scales of spatial resolution. This has been utilised in the current paper to generate nets and geometry discretisations in tandem or to generate geometries over PNs as a function of the scale (of resolution) of road networks. 
That provides opportunities for abstraction and protocol variations based on newly available traffic data and road network topologies.

%========================================
\section{{Related Work}} %and Future Work - Cut to one para, relative to previous Mobiquitous paper, SUMO}}
\label{sec:related}

Stochastic reward PNs and generalised stochastic PNs \cite{amparore201630,chiola1995greatspn,ajmone1985petri}
have been used in scientific modelling, including chemical processes and rail and road system models. However, they assume that stochastic rates are known from the application domain. 
The rewrite rule logic and theory of Maude~\cite{AllMaudeTute2007} is based on foundational work incorporating PN transition rules and reachability into Maude's 
associative and commutative rewriting of multi-sets, part of which can capture PN markings.
QMaude and the umaudemc tools \cite{QMaude2023} export reward models to Storm \cite{dehnert2017storm,hensel2022probabilistic} and other checkers and thus orchestrate parallel rewriting with Markov decision process modelling.
The work reported here is also theoretically informed by our previous work on BeSpaceD \cite{herrmann2017:FormalAnalysisControl,herrmann2019model}, which
used theorem-proving modulo theory based on the Microsoft SMT prover Z3 \cite{Bjoerner2023:Z3SMT}. However, we do not use the BeSpaceD implementation itself in this project.
Spatio-temporal models for formal analysis and property-based testing were presented in \cite{alzahrani2016spatio,spichkova2014modeling}. These works focus on supporting software engineers in understanding temporal models, making formal representations more accessible to industrial applications. 
Another approach to model the spatial aspects of safety-critical systems was presented in \cite{spichkova2014modeling}. That work applies the formal language Focus\textsuperscript{ST} and presents an example system based on interacting autonomous vehicles. 

The work reported in the current paper goes beyond and stands apart from those models above precisely because of its metrics theory, methods, and applications, grounded in metric graphs \cite{BerkolaikoGregory2016Aeit}. The metric graph theory has been developed by applied mathematicians and physicists to model quantum physical systems. To the best of our knowledge, their use in connection with transport/traffic models and formal model-checking is novel.

%===================================
%\vfill
\section{{Conclusions and Future Work}}
The paper briefly introduces metric graphs and their methods, touching on logical and PN specifications of requirements and models. For our \CASTeL\ approach described in~\cite{schmidt2024spatio}, these metric methods must be 
applied to the domain-specific problems of protocol modelling, for both behaviour protocols of traffic in partly autonomous road infrastructure and
communication protocols between cars (or mobile devices in cars and carried by persons)~\cite{PuHT:TVT25}.
Ultimately, such systems must meet specified requirements for road rules, safety, performance, deadlock, and collision avoidance. 
To this end, we discuss various subproblems in stochastic yet discrete PN event modelling and the analysis of continuous space-time models. 

Our models contribute to {\em abstract digital twins} in between macro- and micro-modelling of DTs. The paper also stresses coherence without a single global time in our metric graph model, which aligns with the absence of global time in PNs and the concurrent rewriting of purely functional and local rewrite rules (aka data parallelism) in Maude.

For {\bf future work}, this asynchrony offers a kind of graph-level parallelism, with element-wise (edge and vertex) models executing asynchronously and the overall graph ``controlling'' local time coherence metrically by streaming events between its elements. An implementation could trade parallelism for space-time accuracy. Currently, across the overall graph, we rely on the inherent rewrite parallelism in Maude and use a single possible future point per vehicle or device on any edge: its projected arrival time at the edge-target junction. There are other conceivable tactics and variations, depending on the variables of interest modelled and measured by the metrics involved.
%\begin{enumerate}
   % \item
   
    (1) {\em Node-stop tactic:} Here, a car is never advanced across $(e,0)$ without stopping at $0$. In other words, this time at $(e,0)$ is an explicit global time in the sequence.
    %\item
    
    (2) {\em POI-stop tactic:} Here, a time point marks a Point of Interest (POI), such as an intersection/collision, the beginning/end of a PBB or a congestion, or certain stops of interest at nodes (real vertices or positions on an edge), respectively. Such nodes may be typed by the user, and traffic regulation and delay at the node (construction, for instance) are of interest under certain logical constraints.
    %\item 
    
    (3) {\em {Birds-eye tactic:}} All cars run to their destination exit, i.e., over all edges. Analytics are accumulated during this computation or in a second pass. This is a case of classic batch computation, which can speed up data collection. However, it may require retrospective recomputation, as analytics might now contradict specified coherence requirements (for instance, unrealistically many cars on a stretch of edge with limited lane availability). For certain problems, this batch processing may offer lightweight correction yet provide sufficient modelling accuracy. This approach could be useful for machine learning of patterns (before critical events) and for performance and sensitivity analysis in comparison to more detailed backtracking models.
    %\item 
    
    (4) {\em k-Lookahead tactic:} 
    Here, we calculate forward, but with more polygon points in the future compared to our current model. Nonlinear lookahead is already used for localised micro-model collision prediction in current industrial autonomous-driving software using LIDAR, cameras, and other sensors: one may find collisions, congestion, possible red-light running, animals crossing, or similar patterns in the tentative lookahead. While such behaviour is too complex to model-check at the micro level, our {\em modulo metric-theory} approach may offer a possible separation of concerns towards feasible integration of model-checking and simulation based on formal methods.
% \end{enumerate}

%\bibliographystyle{elsarticle-harv}
\bibliographystyle{elsarticle-num-names}
  
\bibliography{ZoteroCASTeL,CASTEL,ITS}

\end{document}